\documentclass[aps,prd,reprint,amsmath,amssymb,nofootinbib,floatfix]{revtex4-2}
\usepackage[T1]{fontenc}
\usepackage{graphicx}
\usepackage{tikz}

\usetikzlibrary{arrows.meta,decorations.pathmorphing}
\usepackage[colorlinks=true,linkcolor=blue,citecolor=blue,urlcolor=blue]{hyperref}
\usepackage{orcidlink}
\newcommand{\lp}{\ell_{\rm P}}
\newcommand{\ag}{\alpha_g}
\begin{document}
\title{A corpuscular description of cosmologically coupled black holes}

\author{Eliseo Pavone\,\orcidlink{0000-0002-3022-4545}}
\email{eliseo.pavone@pi.infn.it}
\affiliation{Dipartimento di Fisica ``Enrico Fermi'',
Universit\`a di Pisa, Largo Bruno Pontecorvo 3,
I-56127 Pisa, Italy}
\affiliation{INFN, Sezione di Pisa,
Largo Bruno Pontecorvo 3, I-56127 Pisa, Italy}

\begin{abstract}
We investigate the cosmological coupling of black holes
within the quantum $N$-portrait of Dvali and Gomez,
in which a black hole is described as a condensate
of gravitons at the threshold of marginal binding.
We show that an increase in the physical wavelength
of the constituents leads to an increase in the total
energy of the condensate and drives it away from
criticality. The recovery of criticality requires
the production of additional bound gravitons, a
process that we investigate through number-changing
gravitational interactions. Our large-$N$ estimate
indicates that these interactions can supply the
required increase in occupation number on timescales
shorter than those of cosmological evolution.
The resulting cosmological mass evolution is
$\dot M/M\simeq(1-c)H$, where $c$ characterizes
the response of the comoving wave number of the
constituent gravitons to cosmological expansion.
For constant $c$, this gives $M\propto a^{1-c}$. In particular, a constant
comoving wave number yields $M\propto a$, providing
a possible corpuscular interpretation of the comoving
evolution of black-hole horizons.  We further include quantum
depletion and determine when cosmological growth can
dominate Hawking evaporation even for black holes
well within the Hubble radius.
\end{abstract}
\maketitle

\section{Introduction}
Does a black hole become more massive as the universe expands? In general relativity the answer depends on how the local gravitational field is embedded in the cosmological spacetime and on the mass one follows. The McVittie solution and the Einstein--Straus construction illustrate how assumptions about the surrounding matter enter the embedding problem~\cite{McVittie:1933zz,Einstein:1945id}. In spherical symmetry one can track the areal radius of a horizon or evaluate a quasi-local mass on a specified sphere~\cite{Misner:1964je}. Studies of nonsingular black holes show how the mass shift depends on the interior geometry and how the apparent horizon evolves in explicit cosmological solutions~\cite{Cadoni:2023lum,Cadoni:2023lqe,Cadoni:2024rri}.

Cosmological energy shifts of relativistic systems have also
been investigated in the context of cosmological averaging
~\cite{Croker:2019mup}. A recent solution of the linearized
Einstein equations exhibits a quasi-local mass growing as a
power of the scale factor, with the authors distinguishing
this growth from ordinary accretion~\cite{Croker:2026fom}.

Observational studies of supermassive black holes have reported
evidence for a mass evolution correlated with the scale
factor~\cite{Farrah:2023opk}, and cosmological data
have been analyzed within models incorporating such
coupling~\cite{Croker:2024jfg}. However, other analyses
using stellar-mass black holes and high-redshift active
galactic nuclei constrain the proposed growth or suggest
alternative astrophysical interpretations of the
observations~\cite{Andrae:2023wge,Amendola:2023ays,
Lei:2025qff}. Moreover, some exact cosmological embeddings
exhibit no corresponding growth of the black-hole mass
parameter~\cite{Gaur:2023hmk}. The possibility of static
horizons in cosmology has also been explored in
Ref.~\cite{Rasulian:2025jpp}. Cosmological mass coupling
is therefore not assumed here to be a universal property
of black holes.

A microscopic question arises from the work of Faraoni
and Rinaldi on event horizons in time-dependent
geometries~\cite{Faraoni:2024ghi} and, in particular,
on black-hole apparent horizons becoming comoving
with the universe~\cite{cx16-vmpz}. A comoving horizon
has an areal radius growing proportionally to the scale
factor $a$. If the characteristic size of a black hole
increases in this way, what changes in its internal
quantum configuration? The answer also matters for
phenomenological mass laws used to study the competition
between cosmological growth and evaporation~\cite{Calza:2026csk}.

In the quantum $N$-portrait of Dvali and Gomez, a black hole
is described as a bound state of soft gravitons
~\cite{Dvali:2011aa,Dvali:2013eja}.
Although the gravitational interaction between two constituents
is weak, their collective interaction brings each constituent
to the threshold of escape. The resulting critical scaling
and its bosonic realizations have been studied in
Refs.~\cite{Dvali:2012gb,Dvali:2012en,Flassig:2012re,
Muck:2014kea}.
In this picture, Hawking evaporation is interpreted as quantum
depletion of the condensate: the emission of a constituent
is followed by a readjustment of the internal configuration
towards a new critical state with a smaller occupation
number~\cite{Dvali:2011aa,Kuhnel:2014zja,Casadio:2014vja}.
Cosmological growth poses the reverse problem. A larger
critical black hole contains more gravitons, each carrying
less kinetic energy. Understanding this process therefore
requires identifying the origin of the increase in the total
energy of the condensate and the microscopic mechanism through
which additional gravitons are produced to restore criticality.

In this work, we investigate how a critical graviton condensate responds to cosmological expansion within the quantum $N$-portrait, without postulating an incoming flux of matter or radiation. Our starting assumption is that the black hole preserves its marginally bound character on cosmological timescales. The main observation is that, if cosmological expansion increases the characteristic wavelength, this increase reduces both the kinetic energy of the constituents and the magnitude of their gravitational interaction energy; however, the latter decreases faster than the former, resulting in an increase in the total energy of the condensate. At fixed occupation, this process drives the condensate away from criticality. We investigate how the production of additional bound gravitons can restore marginal binding while retaining the energy acquired through cosmological expansion.

The paper is organized as follows. In Sec.~\ref{sec:nportrait}, we briefly review the quantum $N$-portrait of Dvali and Gomez and formulate its criticality condition in terms of the total kinetic and gravitational interaction energies of the condensate. In Sec.~\ref{sec:cosmological}, we extend this description to an FLRW background. We calculate the energy acquired by the condensate through an infinitesimal increase in its physical wavelength and determine the occupation of the corresponding critical state. We find that the fractional increase in the occupation is twice the fractional increase in the wavelength, while the wavelength readjustment associated with graviton production enters only at second order. In Sec.~\ref{sec:scattering}, we investigate number-changing graviton interactions as a possible microscopic mechanism for this readjustment. Within our estimates for the reduced matrix elements and the accessible bound states, we find that the production rate can parametrically accommodate the occupation growth required by criticality in the subhorizon regime. In Sec.~\ref{sec:growth}, we derive the cosmological
evolution of the black-hole mass and occupation number
for a general response $c(a)$, where
$c\equiv d\ln k_\star/d\ln a$ and $k_\star$ is the
characteristic comoving wave number of the constituent
gravitons. For constant $c$, corresponding to
$k_\star\propto a^c$, we obtain $M\propto a^{1-c}$
and $N\propto a^{2(1-c)}$. We then include quantum depletion and determine the condition under which cosmological growth dominates Hawking evaporation. Our conclusions are presented in Sec.~\ref{sec:conclusions}.

\textit{Conventions}: We use units in which the speed of light is unity and retain $\hbar$ and $G$ explicitly. The Planck length is defined as $\lp=\sqrt{G\hbar}$. We use the metric signature $(+,-,-,-)$.

\section{Energy of a marginally bound graviton condensate}
\label{sec:nportrait}

We briefly summarize the quantum $N$-portrait of black holes
proposed by Dvali and Gomez~\cite{Dvali:2011aa,Dvali:2012gb,Dvali:2012en},
expressing the condition of criticality in terms of the kinetic
and gravitational interaction energies of the condensate.
This formulation will be particularly useful when studying
its cosmological evolution.

In the quantum $N$-portrait, a black hole is described as a
condensate of $N$ soft gravitons of characteristic wavelength $L$.
The kinetic energy of each constituent and the dimensionless
gravitational coupling between two constituents are given,
respectively, by
\begin{equation}
 \epsilon\simeq\frac{\hbar}{L},\qquad
 \ag=\frac{\lp^2}{L^2}.
\end{equation}
The gravitational potential energy associated with a pair
of gravitons at a characteristic separation $L$ is
\begin{equation}
 u\simeq-\frac{G\epsilon^2}{L}
 =-\ag\epsilon.
\end{equation}
Although the interaction between individual constituents is
weak, each graviton interacts with the remaining $N-1$
constituents. The collective gravitational potential
experienced by a single graviton is therefore
\begin{equation}
 U\simeq(N-1)u.
\end{equation}
The critical configuration corresponds to the threshold
at which the kinetic energy of a constituent is balanced
by the depth of the collective gravitational potential,
\begin{equation}
 \epsilon+U\simeq0.
\end{equation}
In the large-$N$ limit, this condition gives the characteristic
scaling of the quantum $N$-portrait,
\begin{equation}
 N\ag\simeq1,\qquad
 L_N\simeq\sqrt{N}\,\lp.
 \label{critical}
\end{equation}

It is convenient to express the same condition in terms of
the energy of the entire condensate. We denote by $T$ the
total kinetic energy of the constituents and by $W$ the
total gravitational interaction energy. Summing over the
$N$ constituents and the $N(N-1)/2$ distinct pairs,
respectively, we obtain
\begin{equation}
 T=N\epsilon,\qquad
 W=\frac{N(N-1)}{2}u.
 \label{paircount}
\end{equation}
The kinetic energy and the collective gravitational
potential energy associated with a single constituent
can thus be written as
\begin{equation}
 \epsilon=\frac{T}{N},\qquad
 U\simeq\frac{2W}{N}.
\end{equation}
The factor of two in the second expression arises because
each pair contributes only once to the total interaction
energy, whereas a single constituent interacts with all
the remaining gravitons.

The condition of marginal binding can therefore be expressed as
\begin{equation}
 \frac{T+2W}{N}
 =\epsilon+(N-1)u=0,
 \label{escape}
\end{equation}
or, equivalently,
\begin{equation}
 T+2W=0.\label{marginal}
\end{equation}
This condition reproduces Eq.~\eqref{critical} at leading
order in $1/N$. When $T+2W>0$, the collective gravitational
potential is insufficient to balance the kinetic energy
of a constituent. Conversely, when $T+2W<0$, the
constituent lies below the escape threshold.

Within this effective description, we identify the
black-hole mass with the total rest-frame energy of the
condensate,
\begin{equation}
 M(N,L)=T+W.
\end{equation}
Using Eq.~\eqref{escape}, the mass of a critical graviton
condensate is therefore
\begin{equation}
 M_N\equiv M(N,L_N)
 =\frac{T}{2}
 \simeq\frac{N\hbar}{2L_N}
 \simeq\frac{L_N}{2G}.
 \label{mass}
\end{equation}
We thus recover the characteristic corpuscular scaling
\begin{equation}
 M_N\propto L_N\propto\sqrt{N}.
\end{equation}
The numerical coefficient in Eq.~\eqref{mass} follows
from the adopted normalization of the pair interaction.

The physical motivation for identifying such a critical
condensate with a black hole follows from its mass--radius
relation. Indeed, the Schwarzschild radius associated with
the total energy of the condensate is
\begin{equation}
 r_{\rm s}=2GM_N\simeq L_N.
 \label{schwarzschild}
\end{equation}
The characteristic wavelength of the constituent gravitons
thus coincides, parametrically, with the gravitational
radius of the system. Consequently, the compactness of
the condensate satisfies
\begin{equation}
 \frac{2GM_N}{L_N}\simeq1.
\end{equation}
Although the gravitational coupling between individual
constituents is weak,
\begin{equation}
 \ag\simeq\frac{1}{N}\ll1,
\end{equation}
the collective gravitational interaction is of order unity.
The quantum $N$-portrait therefore describes a black hole
as a macroscopic occupation of weakly interacting gravitons
whose collective gravitational interaction brings the
system to the threshold of marginal binding.

The characteristic relations of the quantum $N$-portrait
can therefore be summarized as
\begin{equation}
 L_N\simeq 2GM_N,\qquad
 N\simeq\frac{L_N^2}{G\hbar}
 \simeq\frac{4GM_N^2}{\hbar}.
 \label{corpuscular_scaling}
\end{equation}
In particular, the occupation number scales with the
horizon area in Planck units, consistently with the
area scaling of black-hole entropy
~\cite{Bekenstein:1973ur,Hawking:1975vcx}. These relations constitute
the starting point of our analysis of black holes in
an expanding universe. In the following, we work at
leading order in $1/N$, approximating
$N(N-1)\simeq N^2$.
\section{Cosmological coupling and the critical occupation}
\label{sec:cosmological}

Having established the energetic description of a critical
graviton condensate, we now investigate how its properties
are affected by cosmological expansion. In particular, we
are interested in understanding whether the black hole can
increase its mass while preserving the condition of
marginal binding introduced in Eq.~\eqref{marginal}.

We first investigate how the kinetic and gravitational
interaction energies of the condensate change in an
expanding background at fixed occupation number. We then
determine how the internal configuration of the condensate
must readjust to recover criticality at the resulting mass.
Throughout this section, we neglect energy losses due to
quantum depletion, which will be included in
Sec.~\ref{sec:growth}.

\subsection{Cosmological growth at fixed occupation}

Let us consider a graviton condensate embedded in a
spatially flat Friedmann--Lema\^{\i}tre--Robertson--Walker
(FLRW) spacetime,
\begin{equation}
 ds^2=dt^2-a^2(t)|d\vec{x}|^2.
\end{equation}
We consider a macroscopic condensate whose characteristic
size is  smaller than the Hubble radius,
\begin{equation}
 \lp\ll L\lesssim H^{-1},
 \qquad H=\frac{\dot a}{a}.
\end{equation}
In the regime $HL\lesssim 1$, we investigate the response
of the graviton condensate to the cosmological expansion.
We describe its internal configuration in terms of the
physical wavelength of its constituents, relating the
evolution of its kinetic and gravitational interaction
energies to that of the cosmological scale factor.

We denote by $k_\star$ the characteristic comoving wave
number of the gravitons constituting the condensate.
Their physical momentum and characteristic wavelength
are therefore given by
\begin{equation}
 p_\star=\frac{\hbar k_\star}{a},
 \qquad L=\frac{a}{k_\star}.
\end{equation}

The distinction between physical and comoving scales is
particularly relevant for a gravitationally bound system.
For a fixed comoving wave number, the physical wavelength
increases proportionally to the scale factor, however,
the gravitons constituting the black hole interact with
each other, and the characteristic comoving wave number
of the condensate may itself evolve in response to
cosmological expansion.

Rather than imposing a specific evolution for the
constituent wavelength, we parametrize the response
of the condensate to the cosmological background by
introducing the dimensionless response parameter
\begin{equation}
 c\equiv\frac{d\ln k_\star}{d\ln a}.
\end{equation}
The corresponding evolution of the physical wavelength is therefore
\begin{equation}
 \frac{\dot L}{L}=(1-c)H.
 \label{response}
\end{equation}
The case $c=0$ corresponds to the standard redshift
of freely propagating gravitons in an FLRW spacetime:
the comoving wave number remains constant, while the
physical momentum decreases and the wavelength grows
proportionally to the scale factor. The parameter $c$
thus measures the departure from this free propagation
regime induced by the collective dynamics of the condensate.
For $0<c<1$, the physical wavelength grows more slowly
than the scale factor, whereas for $c=1$ it remains constant.
Negative values of $c$ are also admissible in principle
and correspond to a wavelength growing faster than the
scale factor. Finally, for $c>1$, the physical wavelength
decreases despite cosmological expansion and leads to a contraction in $L$ that we will not investigate.

This parametrization allows us to investigate the
consequences of cosmological coupling without imposing
a specific microscopic evolution for the characteristic
wavelength of the bound gravitons. In particular, $c$ need
not be constant and may depend on the ratio $HL$ of the
condensate size to the Hubble radius. For ordinary bound
systems, the influence of cosmological expansion on
local dynamics is generally expected to be suppressed
on sufficiently small scales~\cite{Carrera:2008pi},
motivating the possibility that $c\to1$ as $HL\to0$.
Whether a condensate at the threshold of marginal
binding exhibits the same behavior is a dynamical
question. The internal structure of a gravitating
system and the choice of quasi-local mass can also be
relevant to its cosmological coupling
~\cite{Cadoni:2023lqe,Cadoni:2024jxy}.
On the other hand, theoretical models allowing cosmological
mass growth of black holes~\cite{Cadoni:2023lum} and
recent results on comoving apparent horizons
~\cite{cx16-vmpz}, together with observational indications
of mass growth~\cite{Farrah:2023opk}, motivate considering
a departure from $c=1$ even for subhorizon black holes.
As discussed in the Introduction, the existence and
magnitude of this coupling remain debated.
We therefore leave the cosmological response unspecified.
Along a given cosmological trajectory we denote it by
$c(a)$; this notation includes, in particular, a response
of the form $c(a)=c(H(a)L(a))$. Our analysis addresses
the internal readjustment of the critical condensate
for a given response rather than its microscopic
determination.

Extending the picture introduced in
Sec.~\ref{sec:nportrait} to an FLRW geometry, the kinetic and gravitational
interaction energies are evaluated at the instantaneous
physical wavelength. Using Eq.~\eqref{paircount}, we obtain
\begin{align}
 T(N,a,k_\star)
 &\simeq N\frac{\hbar k_\star}{a},\\
 W(N,a,k_\star)
 &\simeq-\frac{N^2}{2}
 \frac{G\hbar^2 k_\star^3}{a^3}.
 \label{flrwpair}
\end{align}

For $c<1$, an increase in the scale factor is
accompanied by an increase in the physical wavelength
of the constituent gravitons. At fixed occupation
number, the kinetic and gravitational interaction energies
have different dependences on the physical wavelength,
\begin{equation}
 T\propto L^{-1},
 \qquad W\propto-L^{-3}.
\end{equation}
As the universe expands, the kinetic energy decreases
because the constituent gravitons become softer. At the
same time, the gravitational attraction weakens as a
consequence of both the decrease in the energy of the
interacting gravitons and the increase in their physical
separation.

The mass of the condensate, given by the sum of these
two contributions, reads
\begin{equation}
 M(N,L)\equiv T+W
 \simeq\frac{N\hbar}{L}
 -\frac{G\hbar^2N^2}{2L^3}.
 \label{mass_function}
\end{equation}
Since the magnitude of the gravitational interaction
energy decreases faster than the kinetic energy,
the total energy of the condensate can increase
as the universe expands, despite the decrease in
the energy of its individual constituents.

The fractional variation of the physical wavelength over
a time interval $\delta t$ is given by
\begin{equation}
 \varepsilon\equiv\frac{\delta L}{L}
 \simeq\frac{\dot L}{L}\delta t
 =(1-c)H\delta t\ll1.\label{vareps}
\end{equation}
Starting from a critical configuration of wavelength $L_N$,
the wavelength after cosmological stretching at fixed
occupation number is therefore
\begin{equation}
 L_{\rm str}=L_N(1+\varepsilon),
\end{equation}
where the subscript identifies a \textit{stretched configuration}.
We can evaluate the variation of the mass from Eq.~\eqref{mass_function}
\begin{equation}
 dM=
 \left.\frac{\partial M}{\partial N}\right|_L dN
 +\left.\frac{\partial M}{\partial L}\right|_N dL,
\end{equation}
where the two partial derivatives, evaluated for an arbitrary
configuration of the condensate, are given by
\begin{align}
 \left.\frac{\partial M}{\partial N}\right|_L
 &\simeq\frac{T+2W}{N}
 =\frac{\hbar}{L}(1-N\ag),\\
 \left.\frac{\partial M}{\partial L}\right|_N
 &\simeq-\frac{T+3W}{L}
 =-\frac{N\hbar}{L^2}
 \left(1-\frac{3}{2}N\ag\right).
\end{align}

Evaluating these expressions on the critical configuration,
where the collective gravitational coupling satisfies
Eq.~\eqref{critical}, we obtain
\begin{align}
 \left.\frac{\partial M}{\partial N}\right|_{L,\rm crit}
 &\simeq0,\\
 \left.\frac{\partial M}{\partial L}\right|_{N,\rm crit}
 &\simeq\frac{M_N}{L_N}.\label{MLcrit}
\end{align}

The first expression reflects the condition of marginal
binding: at fixed wavelength, the kinetic energy of
an additional constituent is compensated, at leading
order, by its gravitational interaction with the
remaining constituents. Consequently, starting from a critical configuration,
the mass variation at first order is entirely determined
by the variation of the physical wavelength. This allows
us to evaluate the effect of cosmological expansion on
the mass of the condensate by initially varying $L$ at
fixed occupation number.

The first-order mass variation is therefore entirely
determined by the variation of the physical wavelength and it is obtained by combining Eqs.~\eqref{MLcrit} and~\eqref{vareps}
\begin{equation}
 \delta M\simeq M_N\varepsilon.
\end{equation}
The physical origin of this result can be seen directly
from the individual variations of the kinetic and
gravitational interaction energies,
\begin{align}
 \delta T&\simeq-2M_N\varepsilon,\\
 \delta W&\simeq 3M_N\varepsilon.
\end{align}
Although the constituent gravitons become softer,
the reduction in the magnitude of the gravitational
binding energy is larger than the reduction in their
kinetic energy. The total energy of the condensate
therefore increases.

To investigate the configuration resulting from this
variation beyond first order, we introduce
\begin{equation}
 M_{\rm str}\equiv M(N,L_{\rm str}),
 \qquad
 \alpha_{\rm str}\equiv\frac{\lp^2}{L_{\rm str}^2}.
\end{equation}
Evaluating the total energy at the modified wavelength
while keeping the occupation number fixed, we obtain
\begin{align}
 \frac{M_{\rm str}}{M_N}
 &\simeq\frac{2}{1+\varepsilon}
 -\frac{1}{(1+\varepsilon)^3}\nonumber\\
 &=1+\varepsilon-4\varepsilon^2
 +O(\varepsilon^3).
 \label{stretched}
\end{align}

However, the resulting configuration is no longer
critical. Indeed, the increase in the physical
wavelength reduces the gravitational coupling between
the constituents, yielding
\begin{equation}
 N\alpha_{\rm str}\simeq
 \frac{1}{(1+\varepsilon)^2}=1-2\varepsilon+3\varepsilon^2+O(\varepsilon^3),
\end{equation}
hence the condensate becomes subcritical,
\begin{equation}
 N\alpha_{\rm str}<1,
 \qquad T+2W>0.
\end{equation}
The collective gravitational attraction is now
insufficient to balance the characteristic kinetic
energy of the constituents.

If the condensate is to preserve its interpretation
as a critical black hole, its internal configuration
must therefore readjust. In particular, the reduction
of the gravitational coupling between individual
constituents must be compensated by an increase
in their occupation number.

\begin{figure*}[t]
\centering
\begin{tikzpicture}[x=1cm,y=1cm,>=Stealth,font=\small]

\definecolor{old}{RGB}{48,77,109}
\definecolor{new}{RGB}{0,116,111}
\definecolor{stretch}{RGB}{183,99,19}

\draw[old,fill=old!4] (0,0) circle (.76);

\draw[stretch,dashed,fill=stretch!4]
 (4.5,0) circle (1.02);

\draw[new,fill=new!4] (9,0) circle (.94);

\foreach \x/\y in {
 -.44/.31,-.18/.48,.22/.48,.45/.24,
 -.55/-.04,-.27/.08,.07/.12,.34/-.08,
 -.37/-.37,-.09/-.24,.19/-.42,.49/-.30,
 .03/-.58,-.11/.29,.31/.23
}{
 \fill[old] (\x,\y) circle (1.25pt);
 \fill[old] ({4.5+1.32*\x},{1.32*\y})
 circle (1.25pt);
 \fill[old] ({9+1.22*\x},{1.22*\y})
 circle (1.25pt);
}

\foreach \x/\y in {
 -.53/.12,.13/.37,-.38/-.46,
 .55/.44,.39/-.57,.07/-.08
}{
 \fill[new] ({9+\x},\y) circle (1.8pt);
}

\draw[->] (0.9,0)--(3.3,0)
 node[midway,above=3pt,align=center]
 {Cosmological\\coupling};

\draw[->] (5.65,0)--(7.9,0)
 node[midway,above=3pt,align=center]
 {Internal relaxation\\at fixed mass};

\node[align=center,below] at (0,-1.06)
 {Critical\\
 $N,L_N,M_N$\\
 $N\ag\simeq1$};

\node[align=center,below] at (4.5,-1.06)
 {Subcritical\\
 $N,L_{\mathrm{str}},M_{\mathrm{str}}$\\
 $T+2W>0$};

\node[align=center,below] at (9,-1.06)
 {Critical\\
 $N+\Delta N,L_{N+\Delta N},M_{N+\Delta N}$\\
 $T+2W\simeq0$};

\fill[new] (3,-2.48) circle (1.8pt);
\node[anchor=west] at (3.1,-2.48)
 {New bound gravitons};

\end{tikzpicture}
\caption{Schematic representation of the response of a
critical graviton condensate to cosmological expansion.
The increase in the physical wavelength at fixed
occupation raises the total energy of the condensate
and reduces its collective gravitational coupling,
resulting in a subcritical configuration.
The production of additional bound gravitons and the
readjustment of the internal configuration restore
criticality at the acquired mass. Both variations
refer to the same increment of the cosmological scale
factor. Changes in radius and occupation are exaggerated.}
\label{cycle}
\end{figure*}
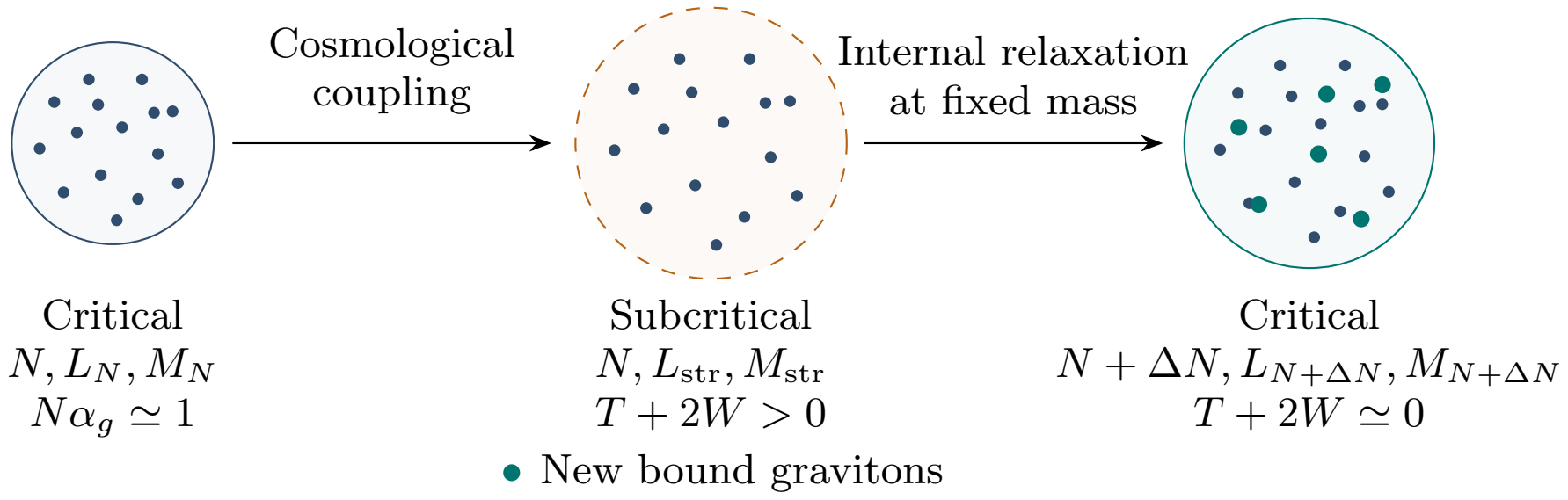

\subsection{Recovery of criticality through graviton production}

The configuration obtained in the previous subsection
has a larger total energy than the initial black hole,
but no longer satisfies the condition of marginal
binding. We now investigate how the production of
additional gravitons can restore criticality while
preserving the energy acquired through cosmological
coupling.

Let $\Delta N$ denote the number of additional
gravitons produced within the condensate. To understand
the energetic cost of this process, we first consider
the addition of gravitons at fixed characteristic
wavelength.

Each additional graviton contributes its kinetic energy
and interacts gravitationally with both the original
constituents and the newly produced gravitons.
The number of additional interacting pairs is therefore
\begin{equation}
 N\Delta N+\frac{\Delta N(\Delta N-1)}{2}.
\end{equation}
Since each pair contributes a gravitational interaction
energy $u\simeq-\ag\epsilon$, the corresponding variation
of the mass at fixed wavelength is
\begin{equation}
 \left.\Delta M_{\Delta N}\right|_L
 \simeq
 \Delta N\epsilon
 -\ag\epsilon
 \left[
 N\Delta N+\frac{\Delta N(\Delta N-1)}{2}
 \right].
 \label{fixed}
\end{equation}

For the addition of a single graviton, the latter expression
reduces to
\begin{equation}
 \left.\Delta M_1\right|_L
 \simeq\frac{\hbar}{L}(1-N\ag).
\end{equation}
This implies that, at criticality, the kinetic energy
of the additional graviton is compensated by its
gravitational interaction with the other constituents.
The energetic cost of producing an additional graviton
at fixed wavelength therefore vanishes at leading order
in $1/N$. However, such a process is incompatible with
the preservation of criticality, since increasing the
occupation number without changing the wavelength
would drive the condensate into a supercritical
configuration. A transition between two critical states
necessarily involves a readjustment of the characteristic
wavelength of the entire condensate.

In the subcritical configuration resulting from
cosmological expansion, however, the collective
gravitational coupling is smaller than unity.
The energetic cost of producing an additional
constituent at the modified wavelength becomes
\begin{equation}
 \left.\Delta M_1\right|_{L_{\rm str}}
 \simeq\frac{\hbar}{L_{\rm str}}
 (1-N\alpha_{\rm str})>0.
\end{equation}
The production of additional gravitons at fixed
wavelength thus requires an increase in the total
energy of the condensate.

The physical process we are interested in, however,
involves a readjustment of the entire condensate.
The characteristic wavelength of the final state
is determined by its new occupation number through
the condition of marginal binding,
\begin{equation}
 L_{N+\Delta N}\simeq\sqrt{N+\Delta N}\,\lp.
\end{equation}
The corresponding mass is
\begin{equation}
 M_{N+\Delta N}\simeq
 \frac{L_{N+\Delta N}}{2G}.
\end{equation}

Comparing the initial and final critical configurations,
we obtain
\begin{equation}
 \frac{L_{N+\Delta N}}{L_N}
 \simeq
 \frac{M_{N+\Delta N}}{M_N}
 \simeq\sqrt{1+\frac{\Delta N}{N}}.
\end{equation}
The energy difference between the two critical
configurations is therefore
\begin{equation}
 \Delta M_{\Delta N}^{\rm crit}
 \simeq M_N
 \left(\sqrt{1+\frac{\Delta N}{N}}-1\right).
 \label{spacing}
\end{equation}
For $\Delta N/N\ll1$, this expression reduces to
\begin{equation}
 \Delta M_{\Delta N}^{\rm crit}
 \simeq\frac{\Delta N}{2N}M_N
 \simeq\frac{\Delta N\hbar}{4L_N}.
\end{equation}

Unlike the energetic cost evaluated at fixed
wavelength at criticality, the energy difference
between two critical configurations is positive.
This difference accounts not only for the energy
of the additional gravitons but also for the
readjustment of the kinetic and gravitational
interaction energies of the original constituents.

The energy required to reach the new critical
configuration is supplied by the increase in the
total energy induced by cosmological coupling.
Assuming that the condensate retains this energy
during its internal readjustment, the final
configuration must satisfy
\begin{equation}
 M_{N+\Delta N}=M_{\rm str}.
\end{equation}

This condition determines the occupation number
and characteristic wavelength of the final
critical state. Combining Eqs.~\eqref{mass}
and \eqref{stretched}, we obtain
\begin{align}
 \frac{L_{N+\Delta N}}{L_{\rm str}}
 &\simeq1-(1-N\alpha_{\rm str})^2,\\
 \frac{\Delta N}{N}
 &\simeq
 N\alpha_{\rm str}
 (2-N\alpha_{\rm str})^2-1.
\end{align}
Expanding these expressions in the fractional
wavelength variation gives
\begin{align}
 \frac{L_{N+\Delta N}-L_{\rm str}}{L_{\rm str}}
 &\simeq-4\varepsilon^2+O(\varepsilon^3),\\
 \frac{\Delta N}{N}
 &\simeq2\varepsilon-7\varepsilon^2
 +O(\varepsilon^3).
 \label{contraction}
\end{align}

The difference between the characteristic wavelengths
of the subcritical and final critical configurations
is therefore of second order in $\varepsilon$,
whereas the increase in the occupation number
is of first order. This reflects the fact that
the energy required to produce additional gravitons
at fixed wavelength is suppressed near criticality.

At leading order, the transition between the
initial and final critical configurations
illustrated in Fig.~\ref{cycle} gives
\begin{align}
 \frac{\Delta M}{M_N}&\simeq\varepsilon,\label{DM}\\
 \frac{\Delta L}{L_N}&\simeq\varepsilon,\\
 \frac{\Delta N}{N}&\simeq2\varepsilon.
 \label{DN}
\end{align}
Here $\Delta M$ and $\Delta L$ denote the variations
between the initial and final critical configurations.

The energy acquired through cosmological coupling
thus determines the increase in the critical
occupation number. Once the corresponding critical
configuration is reached, a further increase in
its occupation along the critical family requires
additional energy.

The remaining question concerns the microscopic
mechanism responsible for the production of
the additional gravitons. In the following
section, we investigate whether number-changing
gravitational interactions within the condensate
can accommodate the occupation growth required
to preserve criticality.
\section{Number-changing scattering in the bound state}
\label{sec:scattering}

In the previous section, we have shown that cosmological
expansion can drive a critical graviton condensate towards
a subcritical configuration. The recovery of criticality
requires the production of additional gravitons and a
readjustment of the characteristic wavelength of the
condensate. We now investigate whether the gravitational
self-interactions of its constituents can account for
the required increase in the occupation number.

In analogy with the corpuscular description of Hawking
evaporation, in which graviton scattering leads to the
depletion of the condensate, we consider scattering
processes that change the number of bound constituents.
Unlike quantum depletion, however, the processes
considered here take place within the condensate and
do not involve the emission of gravitons.
For the relation between multiparticle graviton scattering
and the corpuscular picture of black holes, see
Ref.~\cite{Kuhnel:2014xga}.

Let us consider a generic number-changing channel,
\begin{equation}
 p\longleftrightarrow p+s,
\end{equation}
where $p$ denotes the number of gravitons participating
in the production process and $s$ the number of
additional gravitons produced. Starting from a condensate
with occupation number $N$, the production and annihilation
processes induce the transitions
\begin{equation}
 N\longrightarrow N+s,
 \qquad
 N\longrightarrow N-s,
\end{equation}
respectively.

Since the gravitons participating in the scattering
process are part of a gravitationally bound system,
the energy balance must account for their interactions
with the remaining constituents. As shown in
Sec.~\ref{sec:cosmological}, the kinetic energy required
to produce additional gravitons can be compensated
by the increase in the magnitude of the gravitational
interaction energy during the readjustment of the
condensate. Moreover, the change in the characteristic
wavelength associated with this readjustment is of
second order in $\varepsilon$. To first order, we can
therefore associate the same characteristic kinetic
energy with the incoming and outgoing gravitons,
\begin{equation}
 \epsilon_{\rm str}\simeq\frac{\hbar}{L_{\rm str}}.
\end{equation}

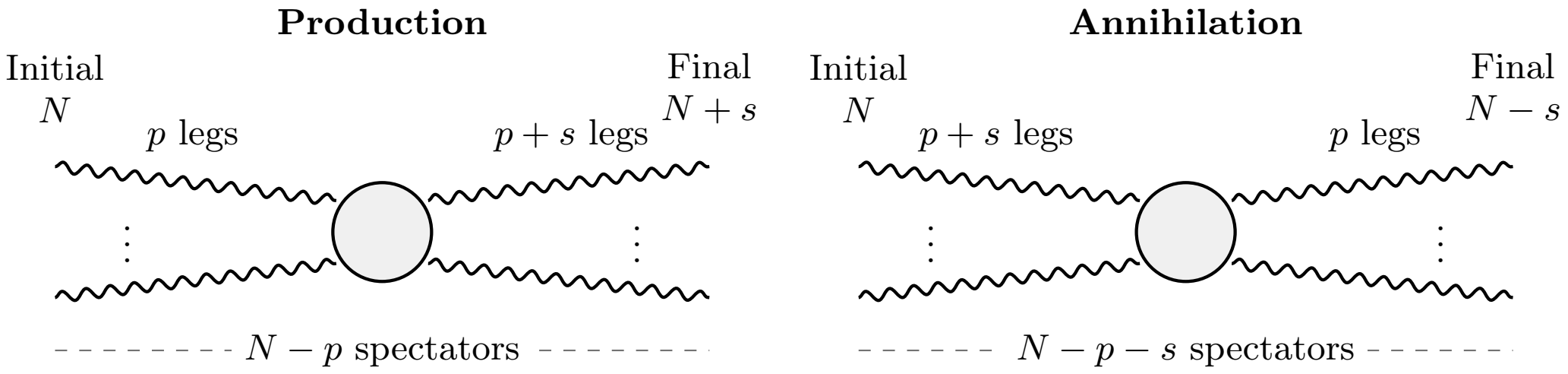
\begin{figure*}[t!]
\centering
\begin{tikzpicture}[x=1cm,y=1cm,font=\small,
 graviton/.style={thick,decorate,
 decoration={snake,amplitude=1.3pt,segment length=6pt}},
 spectator/.style={dashed,black!55,thin}]

\foreach \panelshift/\titletext/\inlegs/\outlegs/\finalocc/\specocc in {
  0/Production/$p$/$p+s$/$N+s$/$N-p$,
  7.0/Annihilation/$p+s$/$p$/$N-s$/$N-p-s$}{
 \begin{scope}[xshift=\panelshift cm]

  \node[font=\small\bfseries] at (2.9,1.83)
  {\titletext};

  \node[align=center] at (.05,1.25)
  {Initial\\$N$};

  \node[align=center] at (5.75,1.25)
  {Final\\\finalocc};

  \node[font=\small] at (1.25,.84)
  {\inlegs\ legs};

  \node[font=\small] at (4.55,.84)
  {\outlegs\ legs};

  \foreach \y in {-.57,.57}{
   \draw[graviton] (.05,\y)--(2.5,{.48*\y});
   \draw[graviton] (3.3,{.48*\y})--(5.75,\y);
  }

  \node at (.68,0) {$\vdots$};
  \node at (5.12,0) {$\vdots$};

  \draw[thick,fill=black!6] (2.9,0) circle (.43);

  \draw[spectator] (.05,-1.03)--(5.75,-1.03);

  \node[font=\small,fill=white,inner sep=3pt]
  at (2.9,-1.03) {\specocc\ spectators};

 \end{scope}
}

\end{tikzpicture}
\caption{Graviton production and annihilation processes
starting from a condensate with occupation number $N$.
The wavy lines represent the gravitons participating
in the scattering process, while the dashed lines
represent the remaining spectator constituents.
The interaction changes the total occupation number
by $+s$ or $-s$, respectively.}
\label{scattering}
\end{figure*}

The production and annihilation processes are
schematically represented in Fig.~\ref{scattering}.
Our aim is to estimate their respective rates,
accounting for the large occupation number of the
condensate and the gravitational coupling between
its constituents. From the net production rate
we will estimate the time required for the condensate
to recover criticality and compare it with the
timescale of the cosmological variation.

To estimate the scattering rates, we must account for
the large occupation number of the condensate.
Let $\hat b$ and $\hat b^\dagger$ denote the annihilation
and creation operators associated with the occupied
graviton mode, satisfying
\begin{equation}
\begin{aligned}
 \hat b|N\rangle&=\sqrt{N}|N-1\rangle,\\
 \hat b^\dagger|N\rangle&=\sqrt{N+1}|N+1\rangle.
\end{aligned}
\end{equation}
The production and annihilation channels introduced
above are associated, respectively, with the operators
\begin{equation}
\begin{aligned}
 \hat{\mathcal O}_+
 &=(\hat b^\dagger)^{p+s}\hat b^p,  
\\
 \hat{\mathcal O}_-
 &=(\hat b^\dagger)^p\hat b^{p+s}.
\end{aligned}
\end{equation}
Their action on the initial condensate state gives
\begin{equation}
\begin{aligned}
 \hat{\mathcal O}_+|N\rangle
 &=\frac{\sqrt{N!(N+s)!}}{(N-p)!}|N+s\rangle,  \\
 \hat{\mathcal O}_-|N\rangle
 &=\frac{\sqrt{N!(N-s)!}}{(N-p-s)!}|N-s\rangle.
\end{aligned}
\end{equation}
The corresponding squared matrix elements associated
with the occupation of the graviton mode are therefore
\begin{equation}
\begin{aligned}
 A_+&\equiv
 |\langle N+s|\hat{\mathcal O}_+|N\rangle|^2  \\
 &=\frac{N!(N+s)!}{[(N-p)!]^2},   \\
 A_-&\equiv
 |\langle N-s|\hat{\mathcal O}_-|N\rangle|^2
\\
 &=\frac{N!(N-s)!}{[(N-p-s)!]^2}.
 \label{occupation}
\end{aligned}
\end{equation}
These factors account for the enhancement of the
scattering amplitudes due to the bosonic occupation
of the initial and final states.

Let us now consider the dependence of the scattering
rates on the gravitational coupling. At tree level,
a graviton scattering amplitude with $2p+s$ external
legs contains $2p+s-2$ powers of the gravitational
vertex coupling. At the characteristic energy scale
of the stretched condensate, each power contributes
a dimensionless factor of order $\sqrt{\alpha_{\rm str}}$.
The gravitational contribution to the squared scattering
amplitude therefore scales as
\begin{equation}
 \alpha_{\rm str}^{2p+s-2}.
\end{equation}

Combining this gravitational contribution with the
occupation factors in Eq.~\eqref{occupation}, and
assuming that the characteristic microscopic timescale
entering the transition rates is set by $L_{\rm str}$,
we estimate the production and annihilation rates as
\begin{equation}
 \Gamma_\pm\sim
 \frac{\alpha_{\rm str}^{2p+s-2}}{L_{\rm str}}A_\pm.
 \label{transition_rates}
\end{equation}
Here we have omitted dimensionless coefficients
associated with the interaction vertices, the spatial
overlaps of the graviton modes and the density of
accessible final states. For an allowed scattering
channel of fixed multiplicity, we assume these
coefficients to be of order unity.

Since each production event increases the occupation
number by $s$, whereas each annihilation event decreases
it by the same amount, the net production rate of
bound gravitons is
\begin{equation}
 \dot N_{\rm est}=s(\Gamma_+-\Gamma_-).
\end{equation}
Assuming common reduced interaction coefficients
and spectral weights for the two directions, we obtain
\begin{equation}
 \dot N_{\rm est}\sim
 \frac{s\alpha_{\rm str}^{2p+s-2}}{L_{\rm str}}
 (A_+-A_-).
 \label{net_production}
\end{equation}
The net variation of the occupation number is thus
determined by the difference between the two occupation
factors.

To evaluate this difference, we note that the occupation
factors satisfy the exact relation
\begin{equation}
 A_-(N)=A_+(N-s).
\end{equation}
For fixed $p$ and $s$, with $(p+s)^2\ll N$,
their leading dependence on the occupation number is
\begin{equation}
 A_\pm=N^{2p+s}
 \left[1+O\left(\frac{1}{N}\right)\right].
\end{equation}
Production and annihilation therefore have the same
leading-order dependence on $N$. The difference between
their occupation factors arises at the next order in
the large-$N$ expansion,
\begin{align}
 A_+(N)-A_-(N)
 &=A_+(N)-A_+(N-s)\nonumber\\
 &\simeq s\frac{dA_+}{dN}\nonumber\\
 &\simeq s(2p+s)N^{2p+s-1}.
 \label{occupation_difference}
\end{align}
Substituting this expression into
Eq.~\eqref{transition_rates}, the difference between
the production and annihilation rates becomes
\begin{equation}
 \Gamma_{\rm net}\sim
 \frac{N}{L_{\rm str}}s(2p+s)
 (N\alpha_{\rm str})^{2p+s-2}.
 \label{rate}
\end{equation}
The corresponding net production rate of bound
gravitons is therefore
\begin{equation}
 \dot N_{\rm est}\sim
 \frac{N}{L_{\rm str}}s^2(2p+s)
 (N\alpha_{\rm str})^{2p+s-2},
 \label{production_rate}
\end{equation}

hence the difference between
the occupation factors favors the production of
additional gravitons. The net production rate estimated above applies to
the internal readjustment of the subcritical
configuration. The number of additional gravitons
that can be accommodated along the critical family
is determined by the energy acquired through
cosmological coupling. Once the corresponding
critical configuration is reached, a further
increase in the critical occupation would require
additional energy. In the absence of cosmological
coupling, the production of a more massive critical
configuration is therefore forbidden by energy
conservation, whereas quantum depletion remains
energetically allowed through the emission of
constituents.

Although production and annihilation have the same
leading-order dependence on the occupation number,
their difference gives rise to a positive net
production rate. The relative asymmetry scales as
\begin{equation}
 \frac{A_+-A_-}{A_+}
 \simeq\frac{s(2p+s)}{N}.
\end{equation}
Despite being subleading in the large-$N$ expansion,
this asymmetry gives a net production rate proportional
to $N$ near criticality. We now investigate whether
this rate allows the condensate to recover criticality
on a timescale shorter than that of the cosmological
variation.

Having established a mechanism for the production of
additional gravitons within the condensate, we now
investigate whether it can supply the increase in
occupation number required by cosmological coupling.

The number of gravitons that must be produced to
restore criticality after a cosmological variation
over a time interval $\delta t$ is determined by
Eq.~\eqref{DN}. The corresponding relaxation time
can be estimated from the net production rate as
\begin{equation}
 \tau_{\rm relax}\simeq
 \frac{\Delta N}{\dot N_{\rm est}}.
 \label{relaxation_time}
\end{equation}
Combining Eqs.~\eqref{DN} and \eqref{production_rate},
we obtain
\begin{equation}
 \tau_{\rm relax}\sim
 \frac{2\varepsilon L_{\rm str}}
 {s^2(2p+s)}
 (N\alpha_{\rm str})^{-(2p+s-2)}.
 \label{relaxation_time_explicit}
\end{equation}
Since the departure from criticality is of order
$\varepsilon$, for $(2p+s)\varepsilon\ll1$ the
leading-order estimate reduces to
\begin{equation}
 \tau_{\rm relax}\sim
 \frac{2\varepsilon L_N}{s^2(2p+s)}.
 \label{relaxation_time_leading}
\end{equation}

The relevant comparison is between the time required
to produce the additional gravitons and the time
interval over which cosmological expansion has
driven the condensate away from criticality.
Using Eq.~\eqref{vareps}, we obtain
\begin{equation}
 \frac{\tau_{\rm relax}}{\delta t}
 \sim\frac{2(1-c)HL_N}{s^2(2p+s)}.
 \label{capacity}
\end{equation}
Whenever this ratio is smaller than unity, the
estimated net production rate is sufficient to
supply the additional gravitons required to restore
criticality. In particular, the condition
$\tau_{\rm relax}\ll\delta t$ identifies the regime
in which the occupation number can readjust rapidly
compared with the cosmological variation.

The explicit dependence on the occupation number
cancels from Eq.~\eqref{capacity}. The relaxation
condition is therefore governed by the size of the
black hole relative to the Hubble radius, the
cosmological response parameter $c$, and the
multiplicity of the scattering process.

Although we have considered a single scattering
channel, the recovery of criticality generally
requires many scattering events. For a given $s$,
the required excess of production over annihilation
events is
\begin{equation}
 \mathcal N_{\rm net}
 =\frac{\Delta N}{s}
 \simeq\frac{2N\varepsilon}{s},
\end{equation}
whereas the total number of scattering events
during relaxation is
\begin{equation}
 \mathcal N_{\rm tot}
 \simeq(\Gamma_++\Gamma_-)\tau_{\rm relax}
 \sim\frac{4\varepsilon N^2}{s^2(2p+s)}.
\end{equation}

Eq.~\eqref{capacity} shows that, for black holes
within the Hubble radius, a single low-multiplicity
scattering channel can already supply the additional
gravitons within the cosmological time interval
$\delta t$. Higher-multiplicity processes may extend
this result to black holes approaching the Hubble
scale, although the distinction between the background
FLRW geometry and the local black-hole geometry
becomes less clear in this regime.
Furthermore, when several independent scattering
channels are accessible, their contributions to the
net production rate are additive.

Within the adopted rate estimate, gravitational
self-interactions can therefore sustain the occupation
growth required to preserve criticality during
cosmological expansion. We now investigate the
resulting evolution of the black-hole mass.
\section{Mass growth and quantum depletion}
\label{sec:growth}

In the previous sections, we have investigated how
cosmological expansion modifies the energy of a critical
graviton condensate and how number-changing interactions
among its constituents can restore criticality at a
larger occupation number. We now study the cosmological
evolution resulting from the repetition of this process
and derive the corresponding growth laws for the mass,
characteristic wavelength and occupation number of
the black hole.

Besides changing the number of bound gravitons,
gravitational interactions among the constituents
can also lead to their emission from the condensate
through quantum depletion. We therefore extend our
description to include this process and determine
the conditions under which cosmological growth
dominates Hawking evaporation.

\subsection{Cosmological evolution along the critical family}

As the universe expands, the condensate undergoes
successive cycles of cosmological coupling and internal
relaxation. Each critical configuration reached at the
end of a cycle constitutes the initial configuration
for the next one. When the relaxation condition derived
in Sec.~\ref{sec:scattering} is satisfied, the condensate
can follow the critical family throughout its
cosmological evolution.

\begin{figure}[t!]
\centering
\resizebox{\columnwidth}{!}{%
\begin{tikzpicture}[x=1cm,y=1cm,>=Stealth,font=\small]

\definecolor{stretch}{RGB}{183,99,19}
\definecolor{production}{RGB}{0,116,111}
\definecolor{criticalred}{RGB}{185,32,38}

\draw[->] (0,0)--(9.2,0) node[right] {$N/N_i$};
\draw[->] (0,0)--(0,4.7) node[above] {$M/M_i$};

\foreach \n in {1.0,1.2,1.4,1.6}{
 \draw ({12*(\n-0.95)},0.07)
 --({12*(\n-0.95)},-0.07)
 node[below] {\n};
}

\foreach \m in {1.0,1.1,1.2,1.3}{
 \draw (0.07,{12*(\m-0.95)})
 --(-0.07,{12*(\m-0.95)})
 node[left] {\m};
}

\draw[criticalred,thick,
 domain=0.95:1.70,samples=150,smooth,variable=\u]
 plot ({12*(\u-0.95)},{12*(sqrt(\u)-0.95)});

\node[criticalred,anchor=west]
 at (4.4,1.35) {$M_N\propto\sqrt{N}$};

\pgfmathsetmacro{\stretchfrac}{0.06}
\pgfmathsetmacro{\growth}{
 2/(1+\stretchfrac)-1/(1+\stretchfrac)^3
}

\foreach \i in {0,...,4}{

 \pgfmathsetmacro{\na}{\growth^(2*\i)}
 \pgfmathsetmacro{\nb}{\growth^(2*(\i+1))}
 \pgfmathsetmacro{\ma}{sqrt(\na)}
 \pgfmathsetmacro{\mb}{sqrt(\nb)}

 \coordinate (start) at
 ({12*(\na-0.95)},{12*(\ma-0.95)});

 \coordinate (top) at
 ({12*(\na-0.95)},{12*(\mb-0.95)});

 \coordinate (end) at
 ({12*(\nb-0.95)},{12*(\mb-0.95)});

 \draw[stretch,very thick,->] (start)--(top);

 \draw[production,very thick,->] (top)--(end);

 \fill[criticalred] (start) circle (1.7pt);
 \fill[criticalred] (end) circle (1.7pt);
}

\draw[stretch,very thick,->]
 (0.5,-0.75)--(1.2,-0.75);
\node[anchor=west] at (1.4,-0.75)
 {Cosmological coupling ($N$ fixed)};

\draw[production,very thick,->]
 (0.5,-1.30)--(1.2,-1.30);
\node[anchor=west] at (1.4,-1.30)
 {Internal relaxation ($M$ fixed)};

\fill[criticalred] (0.85,-1.85) circle (1.7pt);
\node[anchor=west] at (1.4,-1.85)
 {Critical configurations};

\end{tikzpicture}%
}
\caption{Successive cycles of cosmological coupling
and internal relaxation in the $(N,M)$ plane.
Cosmological expansion increases the mass at fixed
occupation number (orange arrows), while the production
of additional gravitons restores criticality at the
acquired mass (green arrows). Each critical configuration
becomes the starting point of the subsequent cycle.
The fractional variations are exaggerated for
illustrative purposes.}
\label{cycleMN}
\end{figure}
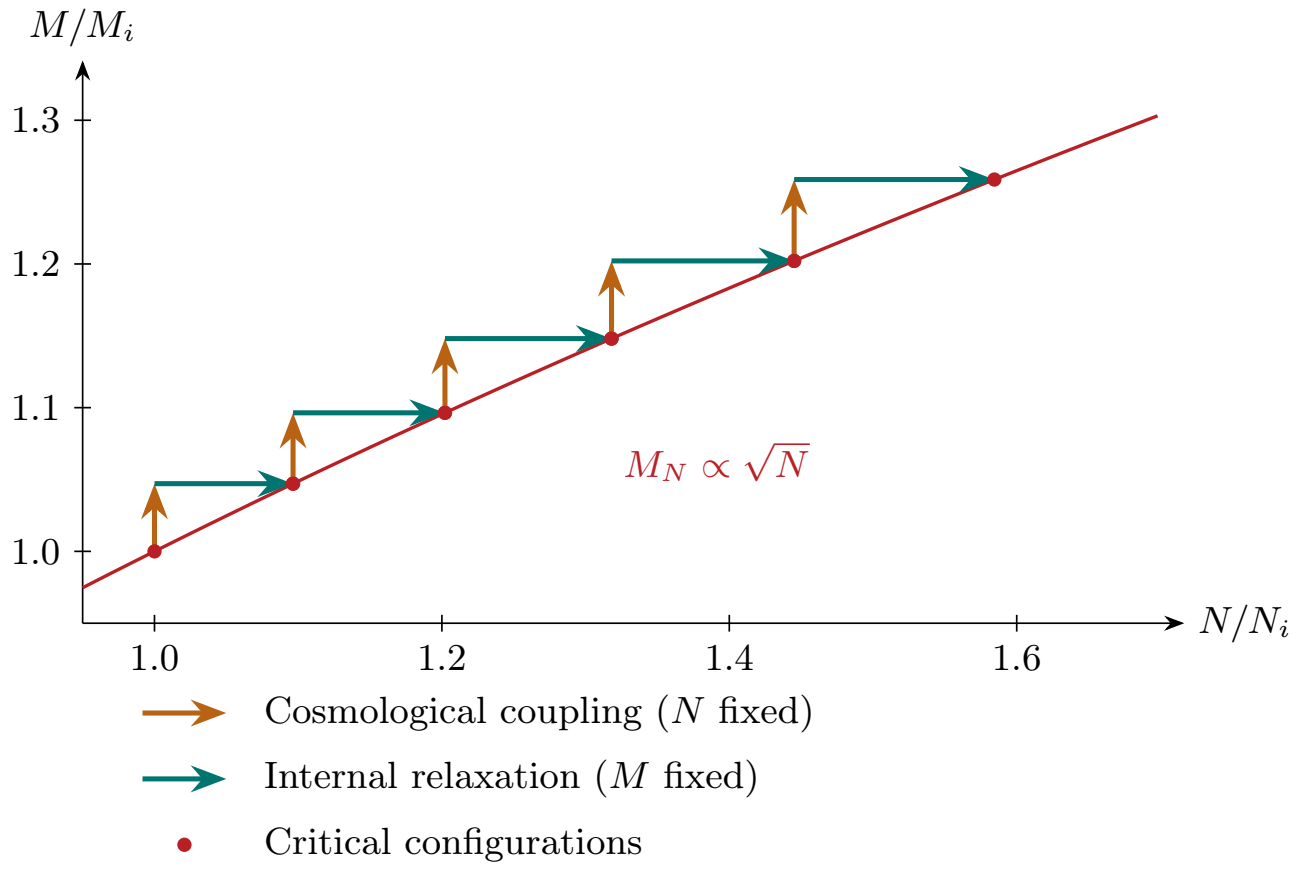

This process is illustrated in Fig.~\ref{cycleMN}
in the $(N,M)$ plane. The vertical displacements
represent the increase in mass induced by cosmological
coupling at fixed occupation number, whereas the
horizontal displacements describe the production of
additional gravitons at the acquired mass. The endpoints
of successive cycles lie on the critical curve
$M_N\propto\sqrt{N}$.

Since the wavelength readjustment during internal
relaxation enters only at second order in $\varepsilon$,
the evolution along the critical family is determined,
at leading order, by the wavelength variation induced
by cosmological expansion. Dividing the variations
in Eqs.~\eqref{DM}--\eqref{DN} by $\delta t$ and using
Eq.~\eqref{vareps}, we obtain
\begin{equation}
 \begin{aligned}
  \frac{\dot M}{M}
  &\simeq\frac{\dot L}{L}\simeq(1-c)H,\\
  \frac{\dot N}{N}
  &\simeq2(1-c)H.
 \end{aligned}
 \label{growth}
\end{equation}
These equations describe the coarse-grained evolution
of the condensate resulting from successive
cosmological relaxation cycles.

Integrating Eq.~\eqref{growth} for a time-dependent
cosmological response parameter $c$, evaluated along
the evolution of the condensate, we obtain
\begin{equation}
 \frac{M}{M_i}\simeq\frac{L}{L_i}
 \simeq
 \exp\left[\int_{a_i}^{a}(1-c(a'))\,d\ln a'\right],
 \label{integrated_growth}
\end{equation}
where the subscript $i$ denotes the initial critical
configuration. The corresponding occupation number
follows directly from the criticality condition,
\begin{equation}
 \frac{N}{N_i}\simeq
 \left(\frac{M}{M_i}\right)^2.
\end{equation}

Here $c(a')$ denotes the response evaluated along the
evolution of a given condensate; it need not be a universal
function of the scale factor. In particular, if $c=c(HL)$,
Eq.~\eqref{integrated_growth} is an implicit relation, and
the mass evolution must be determined self-consistently
from Eq.~\eqref{growth} with $L\simeq2GM$ and the specified
cosmological background. For a constant $c$ parameter, the
evolution reduces to the power laws
\begin{equation}
 M\propto a^{1-c},\qquad
 L\propto a^{1-c},\qquad
 N\propto a^{2(1-c)}.
 \label{powerlaws}
\end{equation}
In particular, when the characteristic comoving wave
number of the constituents remains constant ($c=0$),
the black-hole mass and gravitational radius grow
proportionally to the cosmological scale factor,
\begin{equation}
 M\propto a,\qquad
 L\propto a,\qquad
 N\propto a^2.
\end{equation}
From the microscopic perspective, the increase in
the black-hole mass is accompanied by the production
of additional gravitons whose characteristic kinetic
energy decreases as $a^{-1}$.

The value of $c$ therefore determines the cosmological
growth law. For $c=1$, the physical wavelength remains
constant and no cosmological growth takes place,
whereas for $c<1$ the black hole evolves towards
critical configurations of increasing mass and
occupation number.

These results provide a possible corpuscular interpretation
of the cosmological mass scaling $M\propto a^k$ discussed
in the literature~\cite{Farrah:2023opk,Cadoni:2023lum,
Cadoni:2023lqe}, with the coupling exponent identified
here as $k=1-c$ for constant $c$ (and as the instantaneous
logarithmic slope when $c$ varies). In particular, the case
$c=0$ reproduces the linear mass scaling obtained for
nonsingular black holes in general relativity
~\cite{Cadoni:2023lum}. Within our corpuscular mass--radius
relation, it also corresponds to a comoving gravitational
radius, providing a possible microscopic interpretation
of the comoving evolution of apparent horizons discussed
in Ref.~\cite{cx16-vmpz}. This correspondence concerns the
scaling of the characteristic radius and does not require
identifying all quasi-local mass definitions with the
rest-frame energy of the condensate.

\subsection{Competition with quantum depletion}

The cosmological growth derived above competes with
quantum depletion, which in the quantum $N$-portrait
is responsible for Hawking evaporation
\cite{Dvali:2011aa,Kuhnel:2014zja,Casadio:2014vja}.
The scattering of two bound gravitons can transfer
sufficient energy to one of the constituents to
escape the condensate. Accounting for the gravitational
coupling and the number of interacting pairs, the
depletion rate scales as
\begin{equation}
 \Gamma_{\rm dep}\sim
 \frac{N^2\ag^2}{L}\simeq\frac{1}{L},
 \label{depletion_rate}
\end{equation}
where we have used Eq.~\eqref{critical}.

Since the energy difference between adjacent critical
configurations is of order $\hbar/L$, as follows
from Eq.~\eqref{spacing}, the depletion rate reproduces
the characteristic mass dependence of Hawking
evaporation~\cite{Hawking:1975vcx,Page:1976df}.
Including the cosmological contribution derived in
Eq.~\eqref{growth}, we obtain
\begin{align}
 \dot M&\simeq(1-c)HM
 -\gamma\frac{\hbar}{G^2M^2},\label{mass_depletion}\\
 \dot N&\simeq2(1-c)HN-\frac{16\gamma}{L}.
 \label{depletion}
\end{align}
Here $\gamma$ is the dimensionless Hawking emission
coefficient, accounting for the particle
species and their greybody factors.

Eq.~\eqref{mass_depletion} reproduces the mass evolution
of evaporating cosmologically coupled black holes
studied in Ref.~\cite{Calza:2026csk}, with the coupling
exponent identified as $k=1-c$. In the corpuscular
description, the two contributions originate from
graviton production and depletion, respectively.

For a prescribed positive response $1-c$, imposing
$\dot M=0$ in Eq.~\eqref{mass_depletion} gives the
instantaneous balance mass
\begin{equation}
 M_{\rm eq}=
 \left[\frac{\gamma\hbar}{G^2(1-c)H}\right]^{1/3},
 \label{equilibrium_mass}
\end{equation}
which, for a mass-independent $c$, separates black
holes undergoing cosmological mass growth from those
losing mass through Hawking evaporation. Using Eq.~\eqref{schwarzschild}, the
corresponding characteristic wavelength is
\begin{equation}
 L_{\rm eq}\simeq
 \left[\frac{8\gamma\lp^2}{(1-c)H}\right]^{1/3}.
 \label{equilibrium_scale}
\end{equation}
For $H\lp\ll1$ and fixed positive $\gamma$ and $1-c$,
this scale satisfies
\begin{equation}
 \lp\ll L_{\rm eq}\ll H^{-1}.
\end{equation}
Consequently, for an unsuppressed positive response,
cosmological growth can dominate Hawking evaporation
even for black holes well within the Hubble radius.
If instead $c=c(HL)$, Eqs.~\eqref{equilibrium_mass}
and \eqref{equilibrium_scale} become implicit balance
conditions, and the existence and location of a
subhorizon balance scale depend on the functional
form of the response. In the limit $c=1$, the
cosmological contribution vanishes.

\section{Conclusions}
\label{sec:conclusions}

In this work, we have investigated the cosmological
evolution of black holes within the quantum $N$-portrait
of Dvali and Gomez. We have shown that an increase in
the characteristic wavelength of the constituent
gravitons can lead to an increase in the total energy
of the condensate, despite the decrease in the kinetic
energy of its constituents. This follows from the
different wavelength dependence of the kinetic and
gravitational interaction energies.

When cosmological coupling stretches the constituent
wavelength, it drives the condensate towards
a subcritical configuration, whose energy determines
the occupation number of the new critical state.
The recovery of criticality requires the production
of additional gravitons at first order in the
cosmological variation, while the readjustment of
their characteristic wavelength enters only at
second order. We have investigated number-changing
graviton interactions as a microscopic mechanism
for this process. Within our rate estimate, the
asymmetry between production and annihilation
provides sufficient net graviton production to
restore criticality on a timescale shorter than
that of the cosmological variation for black holes
well within the Hubble radius.

The repetition of cosmological coupling and internal
relaxation leads to an evolution along the critical
family, with $M\propto L\propto a^{1-c}$ and
$N\propto a^{2(1-c)}$ for a constant  $c$. The cosmological coupling exponent used in the literature,
$k=1-c$, thus acquires a corpuscular interpretation
in terms of the evolution of the characteristic
comoving wave number of the constituent gravitons.
In particular, a constant comoving wave number
yields $M\propto a$, providing a possible microscopic
interpretation of the comoving evolution of black-hole
apparent horizons discussed in general relativity
~\cite{cx16-vmpz}. For a varying response, the evolution
is instead given by Eq.~\eqref{integrated_growth},
with $c(a)$ evaluated along the condensate trajectory.

Finally, we have included quantum depletion and
identified the characteristic mass at which
cosmological growth balances Hawking evaporation.
For a sufficiently large positive response $1-c$,
the competition between graviton production and
depletion allows cosmological mass growth to
dominate evaporation even for black holes whose
gravitational radii are much smaller than the
Hubble radius.

The picture emerging from this analysis is that
cosmological black-hole growth can be understood
as the evolution of a marginally bound quantum
system towards configurations containing an
increasing number of progressively softer gravitons.
The mechanism described here does not by itself
establish that such growth occurs. In particular,
if $c$ approaches unity as $HL$ decreases, the
cosmological contribution to the mass evolution is
suppressed. A microscopic determination of the
cosmological response parameter $c$, including its
possible dependence on $HL$, would establish the
connection between the internal dynamics of the
condensate and its cosmological mass scaling.
\begin{acknowledgments}
I am grateful to Gabriele Veneziano and Maurizio Gasperini 
for their useful comments. I acknowledge support from INFN 
through the TAsP program (Theoretical Astroparticle Physics). 
This work is funded by the European Union -- Next Generation EU, 
under the Italian National Recovery and Resilience Plan (PNRR), 
M4 C2 -- I1.2 -- MSCA2024\_0000055 
CUP I53C24003970006 (University of Pisa).

Finanziato dall'Unione Europea -- Next Generation EU -- 
M4 C2 -- I1.2 -- MSCA2024\_0000055 
CUP I53C24003970006 (Università di Pisa).

\end{acknowledgments}

\bibliographystyle{apsrev4-2}
\bibliography{biblio2}
\end{document}